# Noise Robustness of Deep-Learning-Based Stress Concentration Factor Estimation from Weld Bead Point Clouds

Mao Yokoyama*[1], Minato Akahori[2], Tetsuo Okada[3], Yasumi Kawamura[3], Ginga Hayakawa[4]

*1) Adjunct Faculty, Faculty of Engineering, Yokohama National University*
e-mail: yokoyama-mao-gj@ynu.ac.jp
*2) Master course student, Graduate School of Engineering Science, Yokohama National University*
*3) Professor, Faculty of Engineering, Yokohama National University*
*4) Technical Staff, Faculty of Engineering Technology Section, Yokohama National University*
**) Corresponding author*

## Abstract

Accurate estimation of the stress concentration factor (SCF) at weld toes is essential for fatigue assessment of welded structures, but the weld toe radius is difficult to measure reliably. In previous work, the authors proposed a Late-Fusion PointNet that predicts the SCF of cruciform joints directly from cross-section point clouds, trained on 100,000 FEM samples ($R^2 = 0.998$ on noise-free data). This paper examines whether such an end-to-end model still works under the measurement noise of smartphone-based 3D scanning. Gaussian noise with standard deviations of 0.05, 0.1, and 0.2 mm is added to the profile heights, and each level is evaluated by Monte Carlo simulation with 100 noise realizations. The model trained only on clean data collapses even at the smallest level (mean trial $R^2 = -3.4$ at 0.05 mm). Noise-augmented training with the noise level drawn per sample from U[0, 0.2] mm restores $R^2$ to 0.858/0.726/0.543 at the three levels and keeps an $R^2$ of 0.963 on clean data; it also generalizes across noise levels better than fixed-level augmentation. A companion study using a convolutional encoder instead of the PointNet encoder shows that augmentation helps a 0.1 mm sampling pitch far more than a 0.25 mm pitch. The results give quantitative guidance on how accurate the measurement must be for smartphone-based SCF estimation.

Keywords: stress concentration factor, point cloud, deep learning, noise robustness, photogrammetry

## 1. INTRODUCTION

Fatigue cracks in welded ship and offshore structures mostly start at weld toes, where the local stress concentration depends on the toe geometry. In practical fatigue assessment, the stress concentration factor (SCF) is estimated by extracting geometric parameters such as the toe radius $\rho$, flank angle $\theta$, and leg length $h_{\mathrm{p}}$ from measured profiles and substituting them into empirical formulae[1–3] or running local finite element analysis. The toe radius, however, is well known to be difficult to measure: it is often smaller than one millimetre and has an irregular shape, and small errors in its estimate lead to large errors in the SCF. This is the motivation for end-to-end approaches, which predict the SCF directly from the measured surface without explicit parameter extraction.

Deep learning on point clouds is a natural tool for this purpose. Schubnell et al.[4] estimated SCFs of butt joints from 3D surface scans with PointNet++[5] ($R^2 = 0.947$) and with an estimator based on the 2DLaserNet architecture[6] ($R^2 = 0.97$). The authors previously developed a parametric surrogate model of cruciform joints trained on 100,000 finite element analyses[7, 8]. As its end-to-end version, they also developed a Late-Fusion PointNet[9], which takes the cross-section point cloud and the plate thicknesses as separate inputs. It achieved $R^2 = 0.998$ under axial loading, clearly above the empirical formulae[1–3] evaluated on the same dataset.

These accuracies, however, are obtained on noise-free FEM-generated profiles. In the field, measurement noise cannot be avoided, and the key question is how the model behaves under realistic noise. The authors specifically assume smartphone-based photogrammetry as a low-cost measurement method in the field[8]. This paper answers this question in three steps: (i) the sensitivity of the clean-trained model is quantified by Monte Carlo simulation with Gaussian noise at multiple levels; (ii) noise-augmented training is evaluated, comparing per-sample randomization of the noise level (domain randomization) with fixed-level augmentation; and (iii) the influence of the sampling pitch of the input point cloud (0.1 mm vs. 0.25 mm) is examined. From these results, quantitative guidance is obtained on how accurate the measurement must be for reliable smartphone-based SCF estimation.

# 2. DIRECT SCF PREDICTION FROM CROSS-SECTION POINT CLOUDS

## *2.1 FEM dataset*

This study develops an end-to-end deep learning model that predicts the SCF of cruciform joints directly from cross-section point clouds. A large-scale FEM dataset is constructed to train it. The dataset follows the authors’ previous work[7, 9]. A cruciform joint (Fig. 1) is parameterized by the main plate thickness $t$, attached plate thickness $t_\mathrm{p}$, weld leg length $h_\mathrm{p}$, toe radius $\rho$, and flank angle $\theta$. Within the ranges of Table 1, 100,000 parameter sets were generated by uniform random sampling and analysed by two-dimensional plane-stress FEM (Simcenter Femap with Nastran[10]) using a quarter-symmetric model under a unit axial load. Following the IIW recommendation[11], the toe region is discretized with a radial mesh of 0.05 mm element size, and the SCF is defined as the ratio of the maximum surface stress to the nominal stress; the maximum surface stress is evaluated with dummy rod elements on the toe surface[12, 13]. An automatic mesh generator divides a base model into 15 units whose internal nodes follow the parameterized geometry by bilinear interpolation. This makes the whole set of 100,000 FEM runs fully automatic.

Each profile is converted into the network input as follows (Fig. 2): with the main plate surface on the $x$-axis and the attached plate face at $x = 0$, the surface height $y$ is sampled on a fixed grid of 0.1 mm pitch over $0 \leq x \leq 15$ mm, giving 151 points per cross section. The point coordinates are standardized (z-score); the thicknesses $t$ and $t_\mathrm{p}$ are input in their original scale. The 100,000 samples are split 80/20 into training and validation sets. In Fig. 2, the dashed circle of radius $\rho$ is tangent to the flank and the plate surface, and $h_\mathrm{p}$ ends where the flank line meets the plate surface.

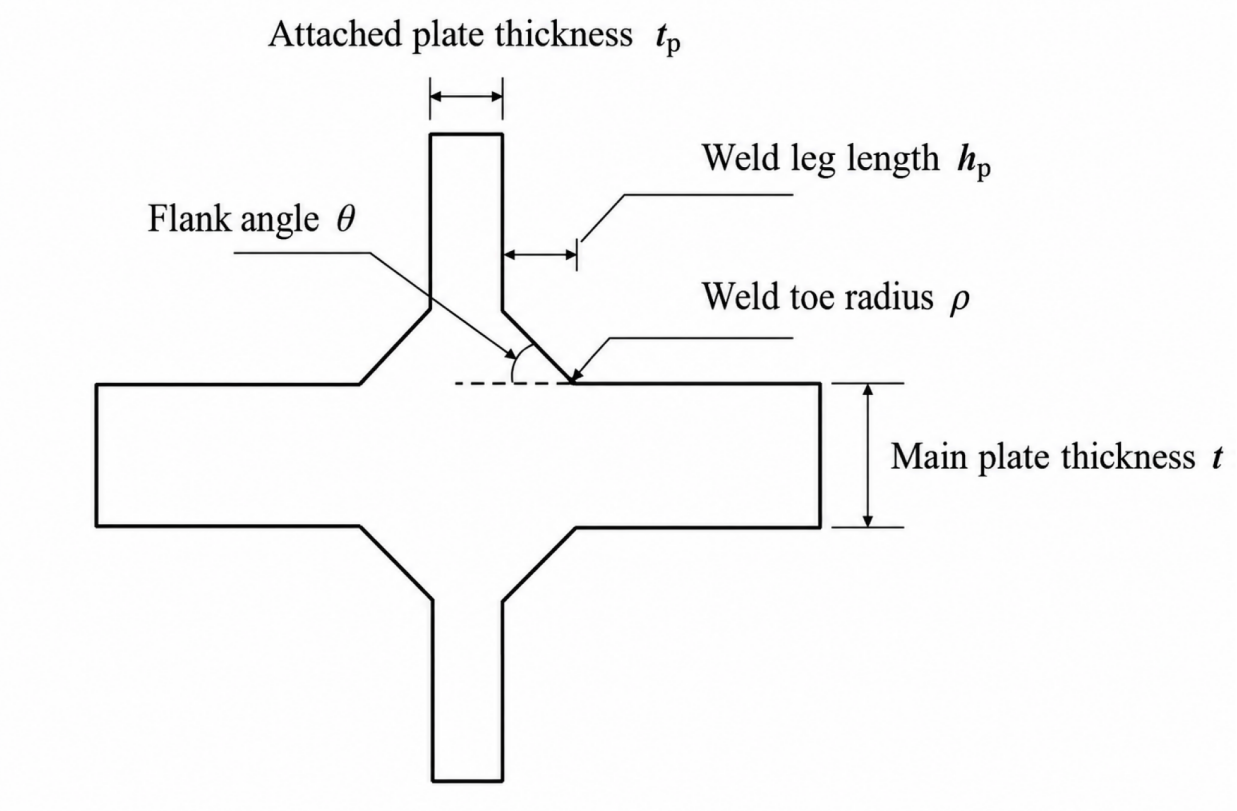

***Fig. 1** Target model: cruciform joint and its geometric parameters.*

***Table 1.** Ranges of the geometric parameters (uniform random sampling)*

| **Parameter** | **Range** |
| --- | --- |
| Main plate thickness $t$ (mm) | 10–120 |
| Attached plate thickness $t_\mathrm{p}$ (mm) | 10–90 |
| Weld leg length $h_\mathrm{p}$ (mm) | 4.0–13.0 |
| Weld toe radius $\rho$ (mm) | 0.3–3.0 |
| Flank angle $\theta$ (deg) | 30–60 |

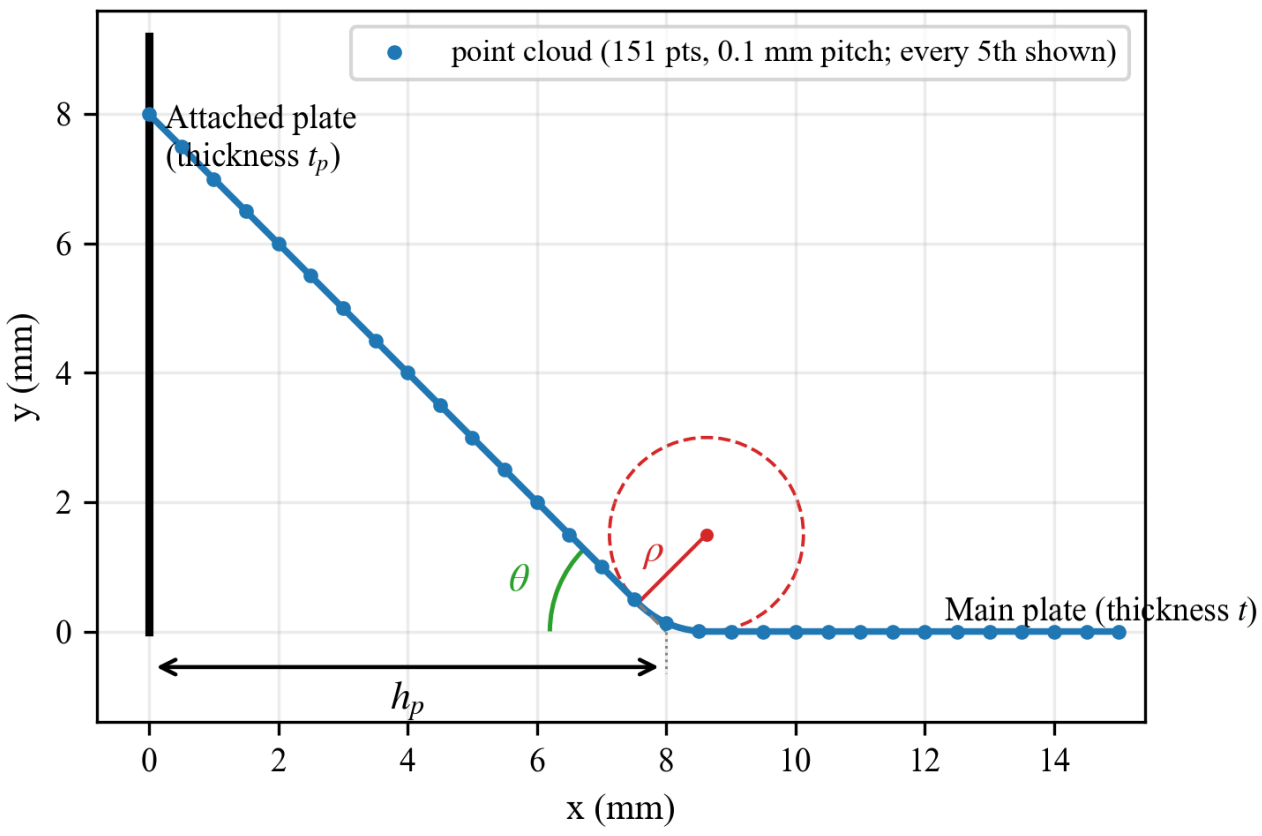

***Fig. 2** Cross-section profile near the weld toe and the 151-point input point cloud ($h_p$ = 8 mm, $\rho$ = 1.5 mm, $\theta$ = 45° shown).*

## *2.2 Late-Fusion PointNet*

The model[9] is a PointNet-type regressor[14] (Fig. 3): a shared multilayer perceptron (2→64→128→512, each layer with batch normalization and ReLU) encodes every point, and symmetric max pooling collects the per-point features into a 512-dimensional global feature vector, which makes the model invariant to point ordering. Because the plate thicknesses are physical scalars rather than coordinates, they are concatenated to the global feature vector only at the regression head (late fusion, 514 dimensions), which then passes through fully connected layers 256→128→1 with dropout 0.3. No T-Net is used since the 2D cross section has a fixed coordinate frame. Training uses the mean squared error loss, AdamW (weight decay $10^{-4}$), OneCycleLR (maximum learning rate $3 \times 10^{-3}$), batch size 256, 100 epochs, and mixed precision. The best epoch is selected by the loss on the clean validation set; the noise evaluations in Sections 3 and 4 are not used for model selection. On noise-free data this model reaches $R^2 = 0.998$ (RMSE 0.0351, MAE 0.0226). As noted above, the max-pooling encoder makes the model invariant to point ordering, which is what allows PointNet to process unordered point clouds; in this study, however, the input is a fixed, ordered grid, so this invariance is not essential to the task. Even so, the architecture is kept unchanged to remain consistent with the authors’ previous model[9] and to prepare for future unstructured scan input. The influence of the sampling pitch is further investigated in Section 4.3 using a convolutional alternative.

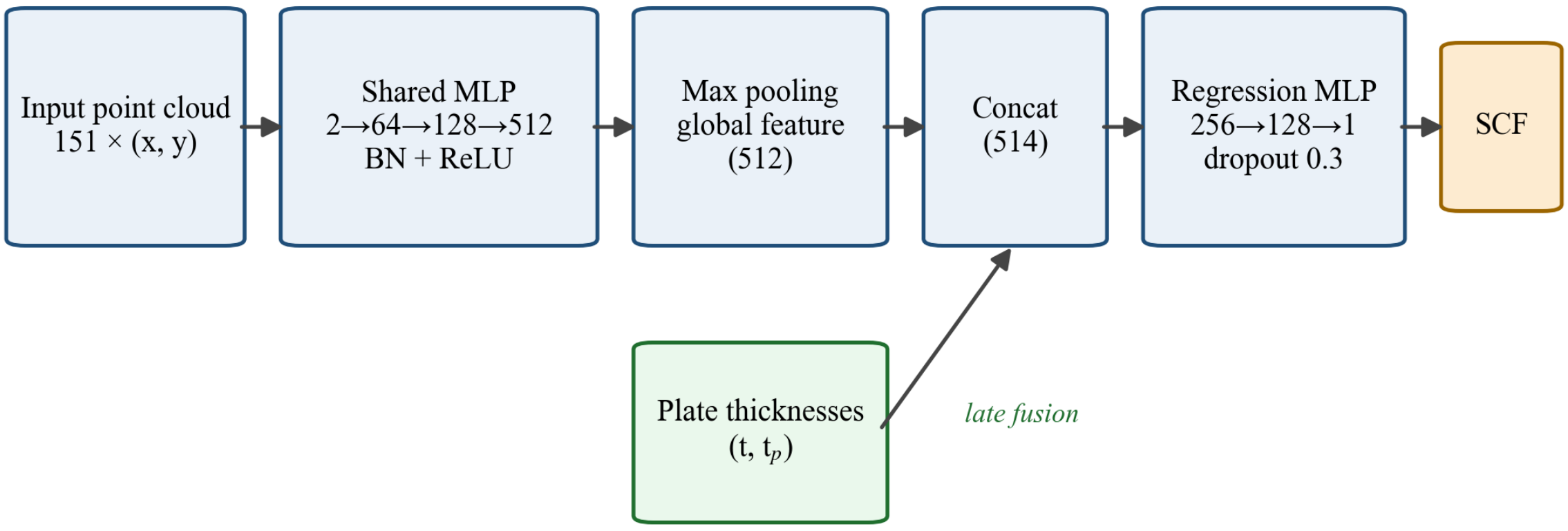

***Fig. 3** Architecture of the Late-Fusion PointNet.*

## 3. NOISE SENSITIVITY OF THE CLEAN-TRAINED MODEL

### *3.1 Noise model and Monte Carlo procedure*

The measurement errors expected from smartphone-based photogrammetry are modeled by adding independent Gaussian noise to the height coordinate of every point of the validation profiles: $y_i \rightarrow y_i + \varepsilon_i$, $\varepsilon_i \sim \mathrm{N}(0, \sigma^2)$. The noise is added to the raw coordinates in millimetres, before the z-score standardization. Three levels of the standard deviation are examined, $\sigma$ = 0.05, 0.1, and 0.2 mm. These cover the range from the accuracy expected under good smartphone conditions to clearly degraded measurements. Fig. 4 shows one realization at the smallest and the largest level, plotted over $x$ = 4–15 mm of the Fig. 2 geometry. At $\sigma$ = 0.2 mm, the noisy profile no longer looks like a physically possible weld surface. This already suggests that this level should be treated as an upper bound, not as a target. For each level, 100 independent noise realizations are drawn over the entire 20,000-sample validation set. The SCF is predicted for every noisy profile, and $R^2$ against the FEM reference is computed for each realization. The mean over the 100 trials is reported. Each model in this study is trained once with a fixed random seed, so the trial-to-trial scatter quantifies the Monte Carlo variability of the noise, not the variability of training.

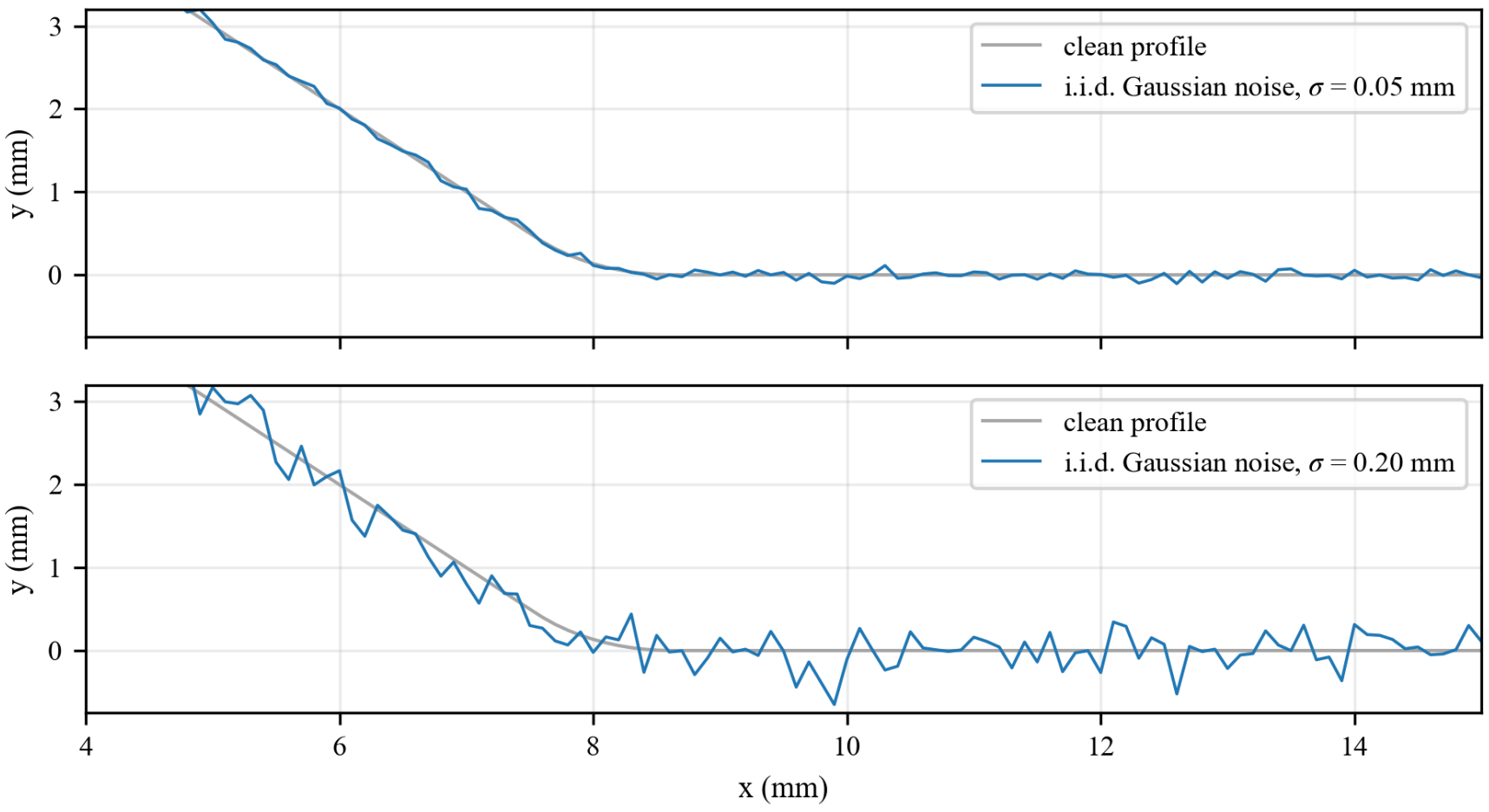

***Fig. 4** Noise realizations on the input profile: $\sigma$ = 0.05 mm (top) and $\sigma$ = 0.20 mm (bottom).*

### *3.2 Collapse under small noise*

Table 2 summarizes the results; the clean column is a deterministic noise-free evaluation. The model trained only on clean FEM data collapses under even the smallest noise level: the mean trial $R^2$ is −3.4 at $\sigma$ = 0.05 mm and becomes far worse at larger levels. The likely cause of this weakness is the global max pooling of the PointNet encoder. Max pooling selects extreme per-point activations, so noise on individual points passes directly into the global feature vector. A model that has never seen noisy inputs has no way to suppress their effect. This confirms that noise-free accuracy values — including the $R^2 = 0.998$ of the baseline — say nothing about how the model will perform in the field.

***Table 2.*** *Mean trial $R^2$ of the clean-trained model under i.i.d. Gaussian noise ($\sigma$ in mm)*

| Training | Clean | $\sigma = 0.05$ | $\sigma = 0.10$ | $\sigma = 0.20$ |
| --- | --- | --- | --- | --- |
| Clean only | 0.998 | −3.4 | −62 | $-8.6 \times 10^3$ |

## 4. NOISE-AUGMENTED TRAINING

### *4.1 Fixed-level augmentation*

Noise-augmented training exposes the network to noisy inputs during training: every sample in every epoch gets a new noise realization, and all other settings are the same as the baseline. The simplest choice, examined first, is to train at one fixed noise level. Table 3 summarizes the results. At its own training level a fixed model performs well — 0.863 for the model trained and evaluated at $\sigma = 0.05$ mm, 0.713 at $\sigma = 0.1$ mm. At other noise levels, however, accuracy drops sharply: the model trained at $\sigma = 0.05$ mm drops to 0.577 at $\sigma = 0.1$ mm and collapses to −1.84 at $\sigma = 0.2$ mm, and the model trained at $\sigma = 0.1$ mm keeps only 0.172 at $\sigma = 0.2$ mm. Fixed training also loses clean-data accuracy as the training level grows (0.948 and 0.864 for fixed 0.05 and 0.1 mm). Since the true measurement noise of a field pipeline is not known in advance and varies with the device, distance, and surface, a model that depends on a single training level is hard to rely on in practice.

### *4.2 Domain randomization of the noise level*

To cover an unknown noise level with a single model, the noise level is instead drawn per sample as $\sigma \sim U[0, 0.2]$ mm — a strategy known as domain randomization[15]. Domain randomization comes from robotics. There, vision models trained only in simulation are moved to the real world by randomizing simulation conditions such as textures, lighting, and camera poses during training. The real environment then looks to the model like just another variation it has already seen. Here the unknown noise of an actual measurement plays that role: as long as it falls within the trained range, it is a variation the model has learned to handle. As Table 3 and Fig. 5(a) show, this gives usable accuracy across the whole range — 0.858, 0.726, and 0.543 at $\sigma = 0.05$, 0.1, and 0.2 mm — with only a small loss of clean-data accuracy (0.998 → 0.963). Compared with the fixed-level models, the randomized model is marginally inferior only at $\sigma = 0.05$ mm (0.858 vs. 0.863, a difference of 0.005) and matches or exceeds them at every other evaluation level, including clean data. The randomized model also gives far more stable predictions. The prediction spread of a profile is defined as the standard deviation of its 100 trial predictions. The mean spread over the validation set falls from 1.28 (clean-trained) to 0.18 (augmented) at $\sigma = 0.05$ mm and from 4.34 to 0.23 at $\sigma = 0.1$ mm — roughly an order of magnitude. In Fig. 5(a), values below the plotted range are written as numbers in the corresponding color. The domain-randomized strategy — one model covering the whole range with near-best accuracy at every level — is the practical choice.

***Table 3.*** *Fixed-level vs. randomized noise augmentation (mean trial $R^2$; $\sigma$ in mm)*

| Training | Clean | $\sigma = 0.05$ | $\sigma = 0.10$ | $\sigma = 0.20$ |
| --- | --- | --- | --- | --- |
| Fixed $\sigma = 0.05$ | 0.948 | 0.863 | 0.577 | −1.84 |
| Fixed $\sigma = 0.10$ | 0.864 | 0.829 | 0.713 | 0.172 |
| $\sigma \sim U[0, 0.2]$ (randomized) | 0.963 | 0.858 | 0.726 | 0.543 |

### *4.3 Influence of the sampling pitch*

It is not obvious whether a denser point cloud helps under noise: more points bring more redundant shape information, but also more noisy inputs. A companion study using a convolutional encoder instead of the PointNet encoder compared the 151-point (0.1 mm pitch) representation with a 61-point (0.25 mm pitch) one, both with the same noise-augmented training (Fig. 5(b)). The denser grid is clearly better at every level (0.866/0.742/0.581 vs. 0.801/0.647/0.488 at $\sigma = 0.05/0.1/0.2$ mm). The reason can be seen in the prediction statistics. With 151 points, augmentation reduces the prediction spread by about 70% compared with the clean-trained model of the same variant (this is a comparison within the same variant, and is different from the order-of-magnitude value in Section 4.2). In other words, the network learns to average the noise out over many redundant points. With 61 points, in contrast, the spread increases: there are too few points for averaging, and the augmentation only adds uncertainty. Denser sampling is therefore necessary for noise-robust end-to-end SCF estimation.

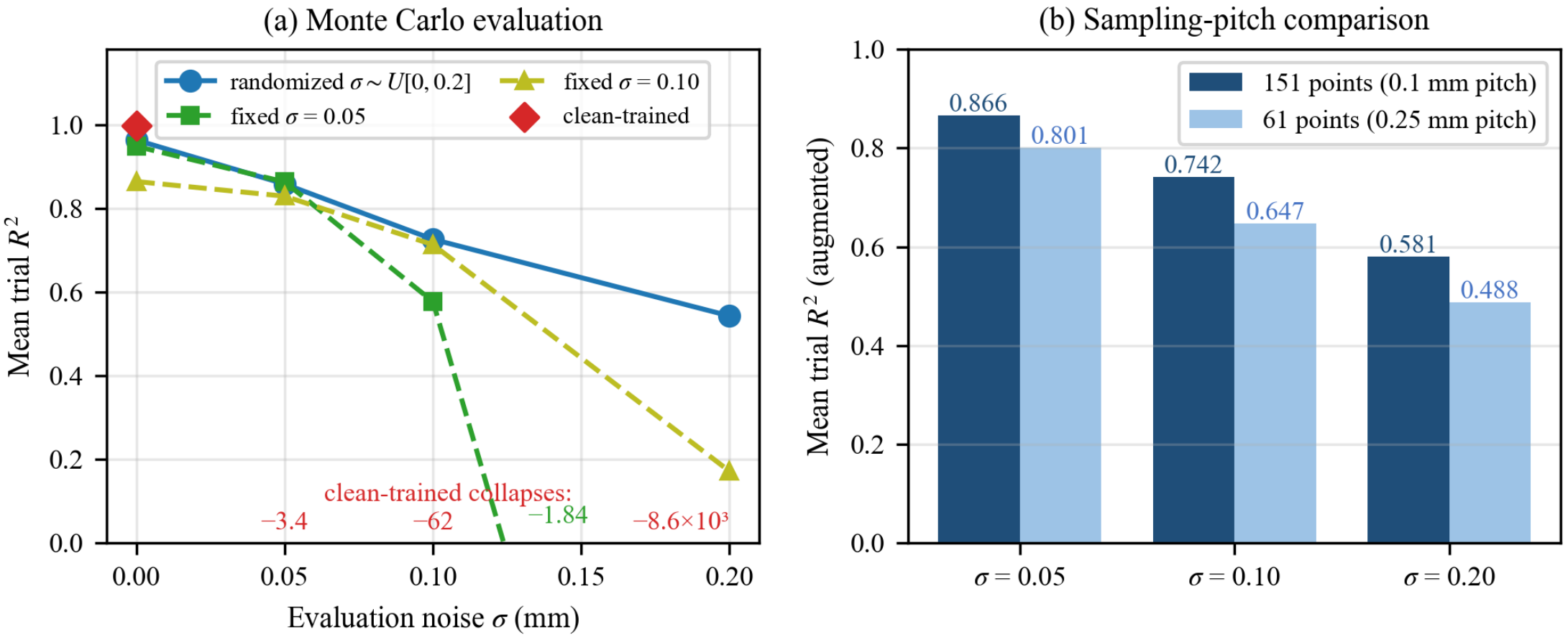

***Fig. 5** Monte Carlo results ($\sigma$ in mm): (a) mean trial $R^2$ vs. evaluation noise level; (b) sampling-pitch comparison.*

## 5. GUIDANCE ON THE REQUIRED MEASUREMENT ACCURACY

The following guidance is a necessary-condition analysis under the i.i.d. Gaussian noise model used in this study. Real photogrammetric errors have additional structure, such as spatial correlation and systematic components; their characterization based on actual measurements is part of ongoing work. Within this model, the $R^2$–$\sigma$ relationship of the augmented model (Table 3) can be used directly as a measurement specification. If $R^2 \approx 0.86$ is taken as the acceptable level, the height noise of the measured profile must be kept at or below about $\sigma = 0.05$ mm. At 0.1 mm the accuracy drops to 0.73, which is useful at most for screening. At 0.2 mm — the level that already looks unphysical in Fig. 4 — the measurement must be regarded as out of specification.

This requirement can be compared with what a smartphone can offer. The ground sampling distance (GSD) of a 48 MP smartphone camera (iPhone 15 Pro Max) at a working distance of 200 mm is about 0.036 mm/pixel. Close-range photogrammetry typically resolves surface detail at 1.5–2 times the GSD[16], i.e. 0.05–0.07 mm at this distance. At 12 MP, or at larger working distances, this value roughly doubles. The GSD describes in-plane resolution, not height accuracy, so this comparison is only a rough guide. Even so, it suggests that the requirement is of the same order as what 48 MP close-range capture can provide, and that little margin is left. Therefore, the actual noise magnitude and its spatial structure in a real smartphone pipeline need to be measured, not assumed. Such measurement-based characterization — together with noise models that reproduce it and architectures that use local geometric neighbourhoods — is the subject of ongoing work.

## 6. CONCLUSIONS

This paper examined the noise robustness of an end-to-end deep-learning SCF estimator for cruciform joints, using Monte Carlo simulation with Gaussian noise on 2D weld-bead cross-section point clouds. The findings are as follows.

(1) The Late-Fusion PointNet trained only on clean FEM data is extremely sensitive to measurement noise: mean trial $R^2$ falls to −3.4 already at $\sigma = 0.05$ mm. Noise-free accuracy alone says nothing about how the model will perform in the field.

(2) Noise-augmented training with the level drawn per sample from U[0, 0.2] mm restores $R^2$ to 0.858/0.726/0.543 at $\sigma = 0.05/0.1/0.2$ mm and keeps an $R^2$ of 0.963 on clean data. Randomizing the level generalizes across noise levels better than fixed-level augmentation — fixed-level models collapse at noise levels away from their training level (−1.84 at $\sigma = 0.2$ mm for the model trained at 0.05 mm) — and keeps clean-data accuracy much better.

(3) A dense sampling pitch is necessary for robustness: in a companion study using a convolutional encoder instead of the PointNet encoder, augmentation with the 0.1 mm pitch (151 points) reduces the prediction spread by about 70% and performs clearly better than the 0.25 mm pitch (61 points), where augmentation increases the spread instead. Whether the same conclusion holds for the main architecture remains to be verified.

(4) For reliable smartphone-based SCF estimation, the height noise of the measured profile should be kept at or below about 0.05 mm under the i.i.d. noise assumption used here. This is of the same order as the surface resolution expected from 48 MP close-range capture, so the requirement can be met, but with little margin. Measurement-based characterization of the actual noise of a smartphone photogrammetry pipeline, including its spatial correlation, and noise models and architectures built on it are the subject of ongoing work.